\documentclass[aip,jcp,article-title,amsmath,amssymb,reprint,floatfix]{revtex4-2}

\usepackage{graphicx}
\usepackage{dcolumn}
\usepackage{bm}
\usepackage[utf8]{inputenc}
\usepackage[T1]{fontenc}
\usepackage{mathptmx}
\usepackage{etoolbox}
\usepackage{siunitx}
\usepackage{enumerate}
\usepackage[hidelinks,pdftitle={Design of de Laval nozzles for gas-phase molecular studies in uniform supersonic flow},pdfauthor={O. Durif}]{hyperref}
\DeclareSIUnit\mbar{mbar}
\DeclareSIUnit\molecules{molecules}
\DeclareSIUnit\slm{slm}

\makeatletter
\def\@email#1#2{%
 \endgroup
 \patchcmd{\titleblock@produce}
  {\frontmatter@RRAPformat}
  {\frontmatter@RRAPformat{\produce@RRAP{*#1\href{mailto:#2}{#2}}}\frontmatter@RRAPformat}
  {}{}
}%
\makeatother

\begin{document}

\title[Design of de Laval nozzles for gas-phase molecular studies in uniform supersonic flow]{Design of de Laval nozzles for gas-phase molecular studies in uniform supersonic flow}

\author{O. Durif}
\email{olivier@durif.fr}
\noaffiliation

\date{10 January 2022 (published); revised arXiv version with post-publication corrections}

\begin{abstract}
A method for designing de Laval nozzles that generate uniform supersonic flows for gas-phase molecular studies at very low temperatures is presented.
The design is tailored for argon, helium, and nitrogen carrier gases up to Mach~5 and down to a few kelvin. Experimental characterizations show that velocity, temperature, and density remain uniform over distances of up to \SI{40}{\cm}, corresponding to kinetic timescales of about \SI{500}{\micro\second} in nitrogen for nozzles with a throat diameter of roughly \SI{3}{\mm}. The design procedure focuses on the diverging section: the isentropic core is calculated following Owen's method for rarefied supersonic flows [J.~M.~Owen, ``An improved method of supersonic nozzle design for rarefied gas flows,'' M.S.\ thesis (University of California, 1950)], and the isentropic wall contour is obtained via the method of characteristics using Cronvich's scheme [L.~L.~Cronvich, ``A numerical-graphical method of characteristics for axially symmetric isentropic flow,'' J.\ Aeronaut.\ Sci.\ \textbf{15}, 155--162 (1948)]. The laminar boundary layer is then accounted for with Michel's integral method [R.~Michel, ``A\'erodynamique: Couches limites, frottement et transfert de chaleur'' (ENSA, 1963)]. This design approach underpins three decades of CRESU experiments (\textit{Cin\'etique de R\'eaction en \'Ecoulement Supersonique Uniforme}, or reaction kinetics in uniform supersonic flow) in molecular physics and laboratory astrophysics. The complete design procedure is provided as an open-source program.

\vspace{0.6em}
\noindent\rule{0.92\textwidth}{0.4pt}\\[0.25em]
{\footnotesize\textit{This article appeared in Phys.\ Fluids \textbf{34}, 013605 (2022) and may be found at \url{https://doi.org/10.1063/5.0060362}. This revised arXiv version incorporates post-publication corrections (including typographical and formula corrections), language editing, redrawn schematics (Figs.~1--6 and 9, with corrected labels in Figs.~2 and 4), an updated vector Fig.~8, a brief note on reactant-seeded flows (Sec.~V~C), and a corrected discussion of planar nozzles with a new Fig.~13; it cites version~1.2 of the accompanying {\upshape\texttt{cresu}} program (\url{https://doi.org/10.5281/zenodo.25562602}).}}
\end{abstract}

\maketitle

\section{\label{sec:level1}Introduction}

Molecular studies in uniform supersonic flows rely on expanding a gas through a contoured de Laval nozzle specifically shaped to maximize the length of the uniform region, and hence the available kinetic observation time.\cite{CRESU_book} Starting from the reservoir (stagnation) conditions (also referred to as ``generating'' conditions in the CRESU literature) at temperature $T_0$ and pressure $p_0$ (subscript~$0$ denotes reservoir quantities), the temperature $T$ and pressure $p$ in the expanded flow are given by the isentropic relations for an ideal gas derived from compressible Bernoulli theory:
\begin{eqnarray}
    T & = & \frac{T_0}{1 + \dfrac{(\gamma - 1)\, M^2}{2}}, \label{eq:isentropic_relation_T} \\
    p & = & p_0 \left(\frac{T_0}{T}\right)^{-\frac{\gamma}{\gamma-1}} = p_0 \left(1 + \frac{\gamma - 1}{2}\, M^2 \right)^{-\frac{\gamma}{\gamma-1}}, \label{eq:pression}
\end{eqnarray}
where $\gamma \equiv C_p/C_v$ is the heat capacity ratio and $M$ is the Mach number. Thus, choosing the carrier gas and the Mach number directly sets the temperature and pressure ratios between the reservoir and the expanded flow.

For chemical kinetics measurements, the nozzle must produce a highly uniform flow in a carrier gas that is as chemically inert as possible so that it does not interfere with the reactants. This article presents a complete design methodology to achieve this goal, together with its software implementation.\cite{olivier_cresu,cresu_zenodo}

\subsection{\label{sec:level2}Overview of uniform supersonic flows in de Laval nozzles for chemical reactivity applications}

\begin{figure}
 \centering
 \includegraphics{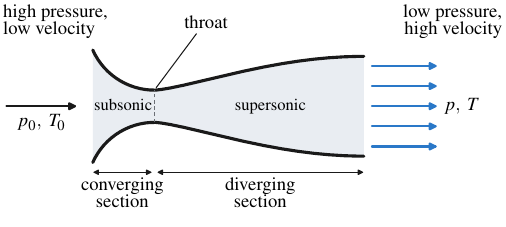}
 \caption{Schematic of a converging-diverging de Laval nozzle.}
 \label{fig:schema_tuyere}
\end{figure}

A de Laval nozzle is a converging-diverging mechanical device (Fig.~\ref{fig:schema_tuyere}) that converts thermal and pressure energy into directed kinetic energy, accelerating a gas to supersonic velocities at the nozzle exit. Originally invented by de Laval in 1888 for steam turbines,\cite{dickinson_2011} the principle was later applied to rocket propulsion by Goddard in 1926.\cite{sutton_history_2006}
Uniform supersonic flows were studied extensively after the Second World War, primarily for military, aeronautical, and aerospace applications.
Their adaptation as wall-less reactors for very low-temperature reaction kinetics was pioneered at the Laboratoire d'A\'erothermique in Meudon\cite{dupeyrat_design_1985} under the name \textit{Cin\'etique de R\'eaction en \'Ecoulement Supersonique Uniforme} (CRESU).
These pioneers developed rarefied-gas de Laval nozzle designs\cite{marquette_etat_1988} based on Owen's isentropic core formulation,\cite{owen_improved_1950} augmented with a boundary-layer correction computed via Michel's integral method.\cite{michel_1963} This experimental approach opened a new research area devoted to gas-phase bimolecular reaction kinetics at very low temperatures.

The CRESU technique was first implemented in the Meudon wind tunnel to investigate ion--molecule reactions relevant to laboratory astrophysics.\cite{rowe_cresu_1987} It was subsequently coupled with pulsed laser photolysis--laser-induced fluorescence (PLP-LIF) to study neutral--neutral reactions, first in Rennes for the $\mathrm{CN + O_2}$ reaction at \SI{26}{\kelvin},\cite{sims_ultralow_1992} and then in Birmingham for rotational energy transfer in $\mathrm{NO + He}$ collisions.\cite{james_total_1997}

Since then, the technique has achieved broad success, with more than \num{150} reactions investigated by the CRESU community, typically at temperatures below \SI{100}{\kelvin}.\cite{potapov_uniform_2017} A hallmark result has been the discovery of reactions whose rate coefficients rise sharply at very low temperatures, departing strongly from Arrhenius behavior.

Meanwhile, in Tucson, Atkinson and Smith\cite{atkinson_design_1995} developed an alternative approach to similar studies. Their nozzle design computes the isentropic core using the method of Moger and Ramsay\cite{moger_supersonic_1964} and applies the integral boundary-layer method of Cohen and Reshotko\cite{cohen_compressible_1956} with a transverse curvature correction following Potter and Carden.\cite{potter_design_1968} Their apparatus uses a solenoid valve to pulse the uniform supersonic flow, greatly reducing gas consumption and allowing operation with much smaller pumping systems.

Several groups worldwide have adopted pulsed supersonic flows, using solenoid or piezoelectric valves for pulsed gas injection. These groups include Lee \textit{et al.}\cite{lee_pulsed_2000} (Boulder), Taylor \textit{et al.}\cite{taylor_pulsed_2008} (Leeds), Spangenberg \textit{et al.}\cite{spangenberg_2004} (G\"ottingen), Schl\"appi \textit{et al.}\cite{schlappi_pulsed_2015} (Zurich), and Abeysekera \textit{et al.}\cite{abeysekera_product_2015} (Detroit, later relocated to Columbia; Broderick \textit{et al.}\cite{broderick_isomer-specific_2018}). In Bordeaux, Daugey \textit{et al.}\cite{daugey_kinetic_2005} developed an apparatus capable of generating continuous uniform supersonic flows down to \SI{56}{\kelvin} with modest pumping speeds (\SI{\sim 1000}{\meter\cubed\per\hour}) by using very narrow nozzles.\cite{daranlot_revealing_2011}

Another advance has been the use of an aerodynamic chopper to pulse CRESU flows (e.g., Morales\cite{morales_2009} and Jim\'enez \textit{et al.}\cite{jimenez_2015}). This approach reduces the required pumping capacity by roughly a factor of 20 compared with continuous operation, lowering gas consumption and enabling access to lower temperatures or pressures.

More recently, flows using mixtures of nitrogen, argon, and helium as carrier gases have been characterized, allowing a wide range of temperatures and pressures to be accessed with a single nozzle.\cite{canosa_design_2016}

Today, uniform supersonic flows are increasingly coupled with advanced molecular detection diagnostics, including photoelectron--photoion coincidence mass spectrometry (PEPICO),\cite{durif_new_2021} chirped-pulse Fourier transform microwave spectroscopy (CP-FTMW),\cite{oldham_chirped-pulse_2014, abeysekera_chirped-pulse_2014} cavity ring-down spectroscopy (CRDS),\cite{suas-david_uniform_2019} and, in the near future, optical frequency combs (OFCs).

\subsection{Outline}

Generating a supersonic flow with the longest possible uniform zone requires determining the optimal nozzle wall contour. In a direct approach, one assumes a nozzle geometry and solves for the resulting flow field, either from the Navier--Stokes equations with wall heat transfer, by Computational Fluid Dynamics (CFD), or from the Boltzmann equation, by Direct Simulation Monte Carlo (DSMC). This approach presupposes that the contour is already known.
When the geometry is unknown, however, an inverse design approach is required: a uniform flow is prescribed at the nozzle exit, and the corresponding wall contour is derived for the desired exit conditions using the method of characteristics. In this paper, we present a general inverse design method for de Laval nozzles as a function of the target exit conditions, together with a Python implementation\cite{olivier_cresu,cresu_zenodo} derived from an unpublished Turbo Basic code originally written in Meudon, enhanced with additional features and improvements.

The remainder of the paper is organized as follows. Section~\ref{sec:profiling_method} details the de Laval nozzle design procedure. Section~\ref{sec:theoretical_characterization} presents the theoretical characterization of the resulting flows. Section~\ref{sec:experimental_setup} describes the experimental setup and flow diagnostics, and Sec.~\ref{sec:results} discusses the experimental results. Section~\ref{sec:outlook} provides an outlook on future applications with next-generation spectroscopic instruments, and Sec.~\ref{sec:conclusion} summarizes our conclusions.

\section{de Laval nozzle design \label{sec:profiling_method}}

\begin{figure}
 \centering
 \includegraphics{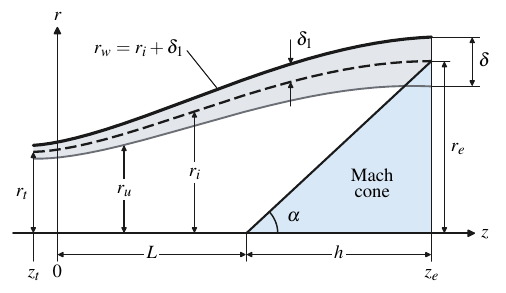}
 \caption{Geometric parameters of a de Laval nozzle, showing the isentropic core and the boundary layer. The origin $z = 0$ is the sonic point on the axis; its offset from the throat $z_t$ and the boundary-layer thickness are exaggerated for clarity.}
 \label{fig:params_tuyere}
\end{figure}

The design of a de Laval nozzle proceeds in two stages:
\begin{enumerate}
 \item The axisymmetric isentropic core contour $(z_i, r_i)$ is computed under Owen's assumptions\cite{owen_improved_1950} by solving the governing equations with the method of characteristics using Cronvich's scheme.\cite{cronvich_1948}
 \item Using the isentropic core profile as an outer boundary condition, the laminar boundary layer is solved via Michel's integral method\cite{michel_1963} to determine the displacement thickness $\delta_1$, which represents the effective mass-flux deficit caused by viscosity and thus the outward wall shift required to preserve the inviscid core flow.
\end{enumerate}
The physical nozzle wall coordinates $(z_w, r_w)$ are then obtained by adding the displacement thickness to the isentropic core contour (Fig.~\ref{fig:params_tuyere}):
\begin{align}
  z_w & = z_i, \\
  r_w & = r_i + \delta_1 .
\end{align}

\subsection{Isentropic core \label{sec:isentropic}}
The isentropic core is calculated using Owen's formulation.\cite{owen_improved_1950} The calculation is carried out in dimensionless variables and subsequently rescaled to physical dimensions using the throat radius $r_t$ before computing the boundary layer. Accordingly, all geometric quantities in this section are dimensionless; full derivations and nondimensionalization details can be found in Owen.\cite{owen_improved_1950} Because the flow is axisymmetric, the computation is two-dimensional and restricted to the upper half-plane of the nozzle.

Five input parameters must be specified: the exit Mach number $M_e$, the carrier-gas heat capacity ratio $\gamma$, the dimensionless nozzle length parameter $L$, the axial coordinate $\epsilon$ marking the matching point near the throat, and the throat radius of curvature $R_{ct}$.
Once these five parameters are set, the numerical construction of the isentropic core follows seven steps:

\begin{enumerate}
 \itemsep0em
 \item Characterization of the flow in the vicinity of the nozzle throat
 \item Determination of the reference mass flow rate at the nozzle throat
 \item Determination of the nozzle exit radius
 \item Determination of the nozzle length
 \item Determination of the Mach number distribution along the nozzle axis
 \item Determination of the first streamline
 \item Determination of the isentropic wall contour
\end{enumerate}
These steps are detailed in Secs.~\ref{sec:step1}--\ref{sec:step7}.

\subsubsection{Characterization of the flow in the vicinity of the nozzle throat \label{sec:step1}}
\begin{figure}
 \centering
 \includegraphics{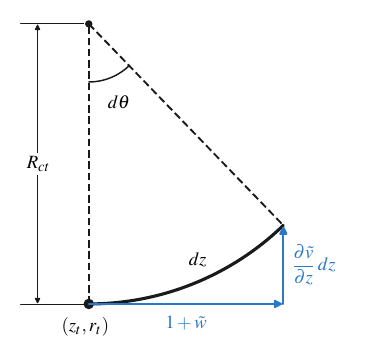}
 \caption{Definition of the radius of curvature $R_{ct}$ of the isentropic core contour at the nozzle throat.}
 \label{fig:radius_curvature}
\end{figure}

First, a geometric constant $K$ that fully characterizes the flow field near the nozzle throat is determined. Derived from the axisymmetric velocity potential equation for an isentropic, irrotational ideal gas under the assumption of linear axial acceleration near the throat,\cite{owen_improved_1950} $K$ is obtained from the cubic equation:
\begin{align}
 \underbrace{\left( \frac{1}{4} - \frac{r_t}{16 R_{ct}}\right)}_{a} \Gamma^3 +
 \underbrace{\left( 2 - \frac{3}{4} \frac{r_t}{R_{ct}}\right)}_{b} \Gamma^2 + {} & \nonumber \\
 \underbrace{\left( 4 - \frac{3 r_t}{R_{ct}}\right)}_{c} \Gamma + {} &
 \underbrace{\left(-\frac{8 r_t}{R_{ct}}\right)}_{d} = 0, \label{eq:flow_vicinity}
\end{align}
where $\Gamma$ is related to $K$ by
\begin{equation}
 \Gamma = (\gamma + 1) K^2 r_t^2 . \label{eq:Gamma}
\end{equation}
Equation~\eqref{eq:flow_vicinity} is a cubic in $\Gamma$ with a closed-form solution once the curvature ratio $r_t/R_{ct}$ is selected. Note that $\Gamma$ depends solely on $r_t/R_{ct}$, whereas $K$ also depends on the carrier gas through $\gamma$.
The dimensionless throat radius is set to $r_t = \num{1}$. The throat radius of curvature $R_{ct}$ is chosen to provide a gradual converging section and avoid boundary-layer separation near the throat, where the flow accelerates rapidly (Fig.~\ref{fig:radius_curvature}). Following Owen,\cite{owen_improved_1950} $r_t/R_{ct} = 1/5$ is commonly adopted as a practical compromise.
To solve for $\Gamma$ [Eq.~\eqref{eq:Gamma}], the change of variable $X = \Gamma + \frac{b}{3a}$ reduces Eq.~\eqref{eq:flow_vicinity} to the depressed cubic form suitable for Cardano's formula:
\begin{equation}
  X^3 + p X + q = 0 ,
\end{equation}
with
\begin{align}
  p & = \frac{c}{a} - \frac{b^2}{3 a^2} = - \frac{1}{3 a^2} \quad \text{(since $b^2 = 1 + 3 a c$)} , \\
  q & = \frac{2 b^3}{27 a^3} - \frac{bc}{3 a^2} + \frac{d}{a} = - \frac{b}{3 a} \left[p + \left(\frac{b}{3 a} \right)^2 \right] + \frac{d}{a} .
\end{align}
Because the discriminant $D = \left( \frac{q}{2} \right)^2 + \left( \frac{p}{3} \right)^3$ is strictly positive, the unique real root is given by
\begin{equation}
 X = \sqrt[3]{-\frac{q}{2} + \sqrt{\left( \frac{q}{2} \right)^2 + \left( \frac{p}{3} \right)^3}} +
      \sqrt[3]{-\frac{q}{2} - \sqrt{\left( \frac{q}{2} \right)^2 + \left( \frac{p}{3} \right)^3}} .
\label{eq:solution_cardan}
\end{equation}
From $X$, one immediately recovers $\Gamma = X - b/(3a)$ and hence $K$ via Eq.~\eqref{eq:Gamma}.

\subsubsection{\label{sec:debit_au_col}Determination of the reference mass flow rate at the nozzle throat}
Mass conservation across every nozzle cross section is later used to locate the isentropic wall along each characteristic line.
At the throat, the dimensionless mass flow rate is given by the integral\cite{owen_improved_1950}
\begin{align}
 I_t = {} & \left( \frac{\gamma -1}{\gamma + 1} \right)^{1/2} \times \nonumber \\
 & \int_{0}^{1} \underbrace{(1 + \tilde{w})}_{V_1} \underbrace{\left[ 1 - \frac{\gamma -1}{\gamma + 1} \left( (1 + \tilde{w})^2 + \tilde{v}^2 \right) \right]^{\frac{1}{\gamma -1}}}_{V_2} \, r\, dr ,
 \label{eq:integrale_ref}
\end{align}
integrated from $r = 0$ to the dimensionless throat radius $r_t = 1$. The factors $V_1$ and $V_2$ follow from the axial and radial perturbation velocities $\tilde{w}$ and $\tilde{v}$:
\begin{align}
 \tilde{w} & = K z_t + \frac{(\gamma + 1)}{4} K^2 r^2 + \frac{(\gamma + 1)^2}{32} K^4 r^4 , \\
 \tilde{v} & = \frac{(\gamma + 1)}{2} K^2 z_t r + \frac{(\gamma + 1)^2}{8} K^4 r^3 z_t + \frac{(\gamma + 1)^2}{16} K^3 r^3 ,
\end{align}
where $r$ is the radial coordinate measured from the symmetry axis, and the axial coordinate of the throat, $z_t$, is
\begin{equation}
 z_t = -\frac{(\gamma + 1) K r_t^2}{2 \left[ 4 + (\gamma + 1) K^2 r_t^2 \right]} .
\end{equation}
Note that, following Owen,\cite{owen_improved_1950} the axial origin $z = 0$ is placed at the sonic point on the symmetry axis rather than at the geometric throat; consequently, $z_t$ lies upstream of the sonic point and is negative.

Numerically, $I_t$ [Eq.~\eqref{eq:integrale_ref}] is evaluated using the trapezoidal rule:
\begin{equation}
\begin{aligned}
 I_t = {} & \left( \frac{\gamma -1}{\gamma + 1} \right)^{1/2} \Delta r_t \\
 & \times \sum_{j=1}^{N} \frac{ V_1(r_j) V_2(r_j)\, r_j + V_1(r_{j-1}) V_2(r_{j-1})\, r_{j-1}}{2},
\end{aligned}
\end{equation}
where $\Delta r_t = 1/N$ is the radial step size for $N$ intervals and $V_1$, $V_2$ are evaluated at $r_j = j\,\Delta r_t$.
This dimensionless throat mass flow rate $I_t$ depends solely on the throat curvature ratio $r_t/R_{ct}$ and the heat capacity ratio $\gamma$.

\subsubsection{Determination of the nozzle exit radius}
At the nozzle exit plane (denoted by subscript~$e$), the isentropic exit radius $r_e$ is related to the dimensionless exit velocity $q_e$ and mass flow rate $I_e$ by
\begin{equation}
 r_{e} = \sqrt{\frac{2 I_e}{q_e (1- q_e^2)^{\frac{1}{\gamma - 1}}}} .
 \label{eq:radius_exit}
\end{equation}
By mass conservation ($I_e = I_t$), $r_e$ follows directly once $q_e$ is expressed in terms of the target exit Mach number $M_e$:
\begin{equation}
 q_e = \frac{M_e}{\sqrt{\frac{2}{(\gamma -1)}+M_e^2}} .
 \label{eq:debit_exit}
\end{equation}

\subsubsection{Determination of the nozzle length}
The exit axial coordinate $z_e$ is the sum of the chosen length parameter $L$ and the axial length (height) $h$ of the exit Mach cone (Fig.~\ref{fig:params_tuyere}):
\begin{equation}
 z_e = L + h .
\end{equation}
The Mach cone length $h$ is fixed by $M_e$ through
\begin{equation}
 h = \frac{r_e}{\tan (\alpha)} ,
\end{equation}
where $\alpha$ is the Mach angle relative to the nozzle axis, given by
\begin{equation}
 \alpha = \arcsin\left(\frac{1}{M_e}\right) . \label{eq:alpha}
\end{equation}
The exit edge of the Mach cone, $(z_e, r_e)$, provides the terminal point of the isentropic nozzle wall. Because $h$ is fixed by $M_e$, the overall nozzle length is controlled exclusively by $L$. Choosing $L$ too small produces an excessively steep divergence angle that promotes boundary-layer separation, whereas choosing $L$ too large allows the boundary layer to grow excessively and encroach on the isentropic core. A practical compromise is to choose $L$ comparable to the Mach cone height $h$, or larger when the axial Mach number distribution requires it [see Eq.~\eqref{eq:chi}]; further physical justification is given by Evvard and Marcus.\cite{evvard_1952}

\subsubsection{Determination of the Mach number distribution along the nozzle axis}
With both ends of the diverging section fixed, the intermediate wall coordinates are determined by prescribing an analytical Mach number distribution $M_\text{axis}(z)$ along the symmetry axis. This distribution must smoothly match the near-throat perturbation solution at $z = \epsilon$ and reach the uniform exit state at the apex of the Mach cone ($z = L$), imposing four boundary conditions:\cite{owen_improved_1950}
\begin{enumerate}[(i)]
 \item Near the throat, at $z = \epsilon$, the Mach number is fixed by
  \begin{equation}
    M_\epsilon = \frac{ \sqrt{2} ( 1 + K r_t \epsilon)}{\left[ (\gamma + 1) - (\gamma -1)(1 + K r_t \epsilon)^2 \right]^{1/2}} .
  \end{equation}
 \item Its axial derivative at $z = \epsilon$ is
 \begin{equation}
    M^\prime_\epsilon = \frac{\sqrt{2} (\gamma + 1) K r_t}{\left[ (\gamma + 1) - (\gamma -1) (1 + K r_t \epsilon)^2\right]^{3/2}} .
 \end{equation}
  \item At the apex of the Mach cone ($z = L$), the Mach number equals $M_e$:
  \begin{equation}
   M_L = M_e .
  \end{equation}
  \item Its axial derivative vanishes at $z = L$, since the Mach number remains constant from $z = L$ to the nozzle exit:
  \begin{equation}
   M^\prime_L = 0 .
  \end{equation}
\end{enumerate}
These four conditions are satisfied by the functional form
\begin{equation}
 M_\text{axis}(z) = C_0 \left[ C_1 - \exp \left[ \left(\frac{L-z}{C_2} \right)^2 \right] \right] ,
 \label{eq:Mach_distribution}
\end{equation}
whose coefficients $C_0$, $C_1$, and $C_2$ are determined by differentiating Eq.~\eqref{eq:Mach_distribution} with respect to $z$:
\begin{equation}
 M^\prime_\text{axis} = \frac{2 C_0 (L - z)}{C_2^2} \exp \left[ \left(\frac{L-z}{C_2} \right)^2 \right] . \label{eq:Mach_distribution_derivative}
\end{equation}
Applying conditions (i)--(iii) to Eqs.~\eqref{eq:Mach_distribution} and \eqref{eq:Mach_distribution_derivative} yields three equations for the three unknowns:
\begin{align}
 M_\epsilon & = C_0 \left[ C_1 - \exp \left[ \left(\frac{L - \epsilon}{C_2} \right)^2 \right] \right], \label{eq:M1} \\
 M^\prime_\epsilon & = \frac{2 C_0 (L - \epsilon)}{C_2^2} \exp \left[ \left(\frac{L - \epsilon}{C_2} \right)^2 \right], \label{eq:M2} \\
 M_e & = C_0 (C_1 - 1) . \label{eq:M3}
\end{align}
To decouple $C_2$ from Eqs.~\eqref{eq:M1}--\eqref{eq:M3}, we introduce the parameter
\begin{equation}
 \kappa = \frac{2 (M_\epsilon - M_e)}{M^\prime_\epsilon (L-\epsilon)} .
 \label{eq:kappa}
\end{equation}
Defining $\chi = \left( \frac{L - \epsilon}{C_2} \right)^2$, Eq.~\eqref{eq:kappa} becomes
\begin{equation}
 \kappa = \frac{1 - \exp{(\chi)}}{\chi \exp{(\chi)}} .
 \label{eq:chi}
\end{equation}
A solution $\chi > 0$ exists only if $-1 < \kappa < 0$, i.e., $L > \epsilon + 2 (M_e - M_\epsilon)/M^\prime_\epsilon$ (\num{12.4} for nitrogen and \num{11.8} for argon and helium with the parameters of Table~\ref{table:application_numerique}). Equation~\eqref{eq:chi} is solved iteratively for $\chi$ to a convergence tolerance of \num{e-6}. The coefficients $C_2$, $C_0$, and $C_1$ then follow directly:
\begin{align}
 C_2 & = \frac{L - \epsilon}{\sqrt{\chi}} , \\
 C_0 & = M^\prime_\epsilon \frac{(L-\epsilon)}{2 \chi \exp{(\chi)}} , \\
 C_1 & = \frac{M_e}{C_0} + 1 .
\end{align}

\subsubsection{Determination of the first streamline by the method of characteristics}

At this stage, the near-throat velocity field, the axial Mach number distribution, and the exit Mach cone are all known.

\begin{figure}
 \centering
 \includegraphics{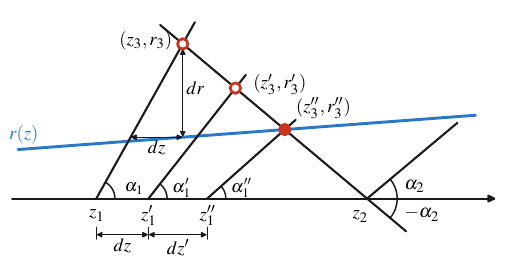}
 \caption{Iterative construction of a mesh node along the first streamline $r(z)$.}
 \label{fig:determination_premiere_ligne_courant}
\end{figure}

Next, a characteristic mesh is constructed from the axis out to the nozzle wall, starting from the Mach cone and a first near-axis streamline. This first streamline is approximated by a straight line,
\begin{equation}
 r(z) = C_m \left( 1 + \frac{r_e - r_t}{L - \epsilon} z \right) ,
 \label{eq:r_z}
\end{equation}
where the constant $C_m$ (typically \num{e-2}) sets the radial mesh resolution.
Nodes along this first streamline are positioned via the method of characteristics following Cronvich.\cite{cronvich_1948} Each new point~3 with coordinates $(z_3, r_3)$ is constructed from two known points $z_1$ and $z_2$ on the symmetry axis (Fig.~\ref{fig:determination_premiere_ligne_courant}). Starting at the apex of the Mach cone, $z_2 = L$, the initial upstream point is chosen as $z_1 = L - 2\Delta z$ with $\Delta z = C_m r_e / \tan\alpha$. The intersection coordinate $z_3$ of the two characteristic rays is
\begin{equation}
 z_3 = \frac{z_1 \tan (\alpha_1) + z_2 \tan (\alpha_2)}{\tan (\alpha_1) + \tan (\alpha_2)} ,
\end{equation}
where the Mach angles $\alpha_1$ and $\alpha_2$ follow from $M_\text{axis}(z)$ via Eq.~\eqref{eq:alpha}.

The radial coordinate $r_3$ is then
\begin{equation}
 r_3 = (z_2-z_3) \tan (\alpha_2) .
\end{equation}
If $r_3$ deviates from the straight-line streamline $r(z_3)$ [Eq.~\eqref{eq:r_z}] by more than the convergence tolerance, $z_1$ is adjusted according to
\begin{equation}
 z_1^\prime = z_1 + dz,
\end{equation}
where $dz = dr/\tan(\alpha_1)$ takes the sign of the radial offset $dr = r_3 - r(z_3)$.

Using the adjusted coordinate $z_1^\prime$ (Fig.~\ref{fig:determination_premiere_ligne_courant}), this step is iterated until $(z_3, r_3)$ converges onto the first streamline [yielding $(z_3^{\prime\prime}, r_3^{\prime\prime})$]. The procedure then marches upstream toward the throat: the converged upstream point $z_1^{\prime\prime}$ becomes the next $z_2$, and the next trial $z_1$ is stepped upstream by the corresponding interval, continuing until the throat is reached and the entire mesh along the first streamline is established.

At each converged node~3 on the first streamline, the local flow variables are evaluated from the upstream and downstream axis points~1 and~2 as\cite{cronvich_1948}
\begin{align}
 q_3 & = \frac{q_1 Q_1 + q_2 Q_2}{Q_1 + Q_2} \label{eq:q_3} , \\
 \theta_3 & = Q_1 \frac{q_3-q_1}{2} = - Q_2 \frac{q_3-q_2}{2} \label{eq:theta_3} , \\
 M_3 & = \sqrt{\frac{2}{(\gamma-1)} \frac{q_3^2}{1-q_3^2}} \label{eq:M_3} , \\
 \alpha_3 & = \arcsin \left( \frac{1}{M_3} \right) \label{eq:alpha_3} , \\
 Q_3 & = \frac{\sqrt{M_3^2 -1 }}{q_3 } \label{eq:Q_3} ,
\end{align}
where the two expressions in Eq.~\eqref{eq:theta_3} are equivalent by Eq.~\eqref{eq:q_3}, $q = \sqrt{w^2 + v^2}$ is the dimensionless flow speed, $\theta$ is the flow deflection angle between the streamline tangent and the symmetry axis, and $Q = \cot(\alpha)/q$.

\subsubsection{Determination of the isentropic wall contour \label{sec:step7}}
\begin{figure}
 \centering
 \includegraphics{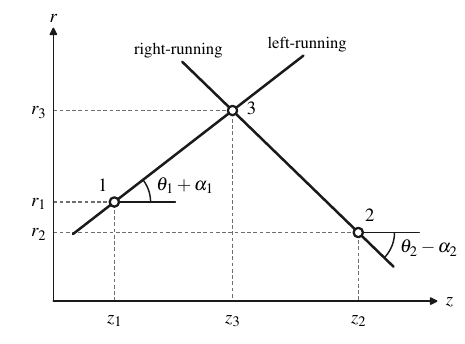}
 \caption{Intersection of left-running and right-running characteristics defining a new mesh node.}
 \label{fig:schema_caracteristics}
\end{figure}

In supersonic flow, the method of characteristics reduces the hyperbolic velocity-potential partial differential equation to ordinary differential relations along two families of characteristic curves. Following Cronvich's transformations,\cite{cronvich_1948} these compatibility relations read
\begin{align}
    d\theta - Q\, dq + \frac{F}{r}\, dr &= 0, \label{eq:differentiel1} \\
    d\theta + Q\, dq - \frac{G}{r}\, dr &= 0, \label{eq:differentiel2}
\end{align}
along the left-running and right-running characteristics, respectively, with
\begin{align}
    F &= \frac{\sin (\theta) \sin (\alpha)}{\sin \left( \theta + \alpha \right)} , \\
    G &= \frac{\sin (\theta) \sin (\alpha)}{\sin \left( \theta - \alpha \right)} .
\end{align}
Equations~\eqref{eq:differentiel1} and \eqref{eq:differentiel2} are integrated numerically using a finite-difference lattice-point scheme. Given two known points~1 and~2, a new mesh point~3 is located at the intersection of the left-running characteristic from point~1 and the right-running characteristic from point~2, each approximated locally by its tangent (Fig.~\ref{fig:schema_caracteristics}). Enforcing both compatibility relations at point~3 yields its coordinates and flow properties:
\begin{align}
 r_3 & = r_2 + (z_3 - z_2) \tan(\theta_2 - \alpha_2) , \\
 z_3 & = \frac{r_2 - r_1 - z_2 \tan(\theta_2 - \alpha_2) + z_1 \tan(\theta_1 + \alpha_1)}{\tan(\theta_1 + \alpha_1) - \tan(\theta_2 - \alpha_2)} , \\
 q_3 & = \frac{q_1 Q_1 + q_2 Q_2 + \frac{F_1 (r_3 - r_1)}{r_1} + \frac{G_2 (r_3 -r_2)}{r_2} +\theta_2 - \theta_1 }{Q_1 + Q_2} , \\
 M_3 & = \sqrt{\frac{2}{(\gamma-1)} \frac{q_3^2}{1-q_3^2}} , \\
 \alpha_3 & = \arcsin \left( \frac{1}{M_3} \right) , \\
 Q_3 & = \frac{\sqrt{M_3^2 -1 }}{q_3 } , \\
 \theta_3 & = \theta_2 - Q_2\left(q_3 - q_2\right) + \frac{G_2}{r_2}\left(r_3-r_2\right) .
\end{align}

\begin{figure}
 \centering
 \includegraphics{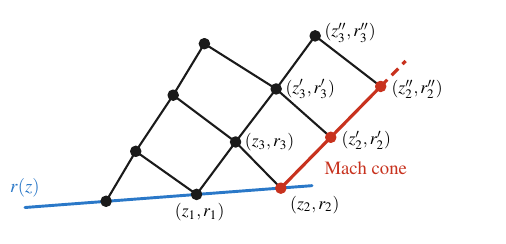}
 \caption{Characteristic mesh marching between the first streamline and the exit Mach cone.}
 \label{fig:diagramme_caracteristique}
\end{figure}

Starting from the known flow field along the first streamline and the Mach cone, the characteristic network is marched outward and upstream toward the throat using Cronvich's scheme.
Beginning from two adjacent points~1 and~2 near the Mach cone, point~3 is computed; this point then becomes the new point~1, while the next point outward along the previous characteristic line (initially the Mach cone) becomes the new point~2, repeating outward along the characteristic until the wall criterion is reached. The sweep is then restarted one step further upstream along the first streamline, continuing all the way back to the throat (Fig.~\ref{fig:diagramme_caracteristique}).

\begin{figure}
 \centering
 \includegraphics[width=\columnwidth]{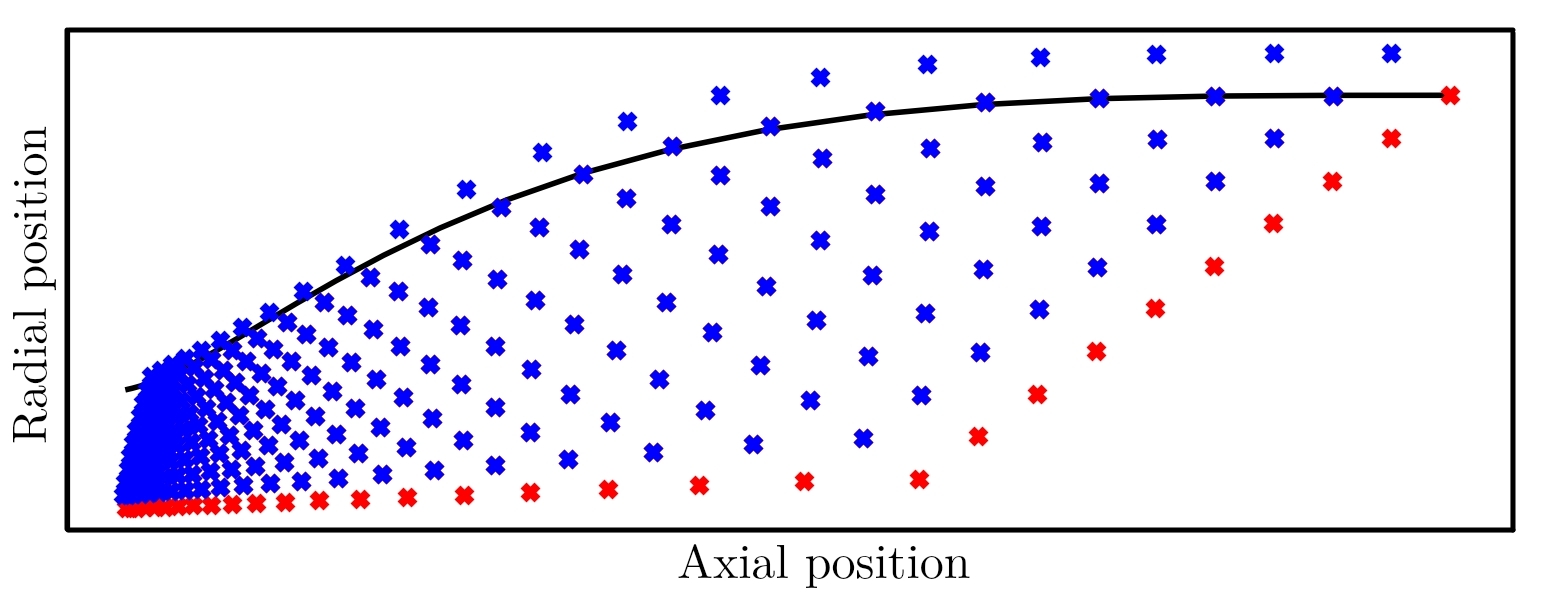}
 \caption{Characteristic mesh nodes (blue) used to determine the isentropic core wall (black curve) from the first streamline and the exit Mach cone (red).}
 \label{fig:diagram_characteristics}
\end{figure}

Along each outward characteristic sweep, the incremental dimensionless mass flux $\Delta Q_\mathrm{flow}$ crossing the radial interval $\Delta r = r_3 - r_1$ between points~1 and~3 is evaluated by the trapezoidal rule:
\begin{equation}
 \Delta Q_\mathrm{flow} = \frac{\Delta Q_\mathrm{flow1} + \Delta Q_\mathrm{flow3}}{2}\,(r_3 - r_1) ,
\end{equation}
where
\begin{align}
 \Delta Q_\mathrm{flow1} &= q_1 ( 1 - q_1^2)^\frac{1}{\gamma-1} r_1 \frac{\sin (\alpha_1)}{\sin (\alpha_1 + \theta_1)} , \\
 \Delta Q_\mathrm{flow3} &= q_3 ( 1 - q_3^2)^\frac{1}{\gamma-1} r_3 \frac{\sin (\alpha_3)}{\sin (\alpha_3 + \theta_3)} .
\end{align}
At each step along the characteristic, $\Delta Q_\mathrm{flow}$ is accumulated into $I_{\Delta Q_\mathrm{flow}}$. Once $I_{\Delta Q_\mathrm{flow}} \ge I_t$, that is, once the cumulative mass flux matches or exceeds the reference throat mass flow rate $I_t$, the outer boundary of the isentropic core has been reached or crossed. Linear interpolation across the final segment (noting that $I_{\Delta Q_\mathrm{flow}}$ already includes the last increment $\Delta Q_\mathrm{flow}$) locates the exact isentropic wall point $(z_i, r_i)$ where mass flux is conserved:
\begin{align}
 r_i & = r_1 + \frac{(I_t - I_{\Delta Q_\mathrm{flow}} + \Delta Q_\mathrm{flow}) (r_3 - r_1)}{\Delta Q_\mathrm{flow}} , \\
 z_i & = z_1 + \frac{(r_i - r_1) (z_3 - z_1)}{r_3 - r_1} .
\end{align}
Connecting the resulting points $(z_i, r_i)$ defines the isentropic core wall contour (Fig.~\ref{fig:diagram_characteristics}).

To prepare for the boundary-layer calculation, the local flow angle $\theta_i$ and Mach number $M_i$ along the isentropic core wall are similarly interpolated:
\begin{align}
 \theta_i & = \theta_1 + \frac{(r_i - r_1)(\theta_3 - \theta_1)}{r_3 - r_1} , \\
 M_i & = M_1 + \frac{(r_i - r_1)(M_3 - M_1)}{r_3 - r_1} . \label{eq:Mach_Mi}
\end{align}

\subsubsection{Results of the isentropic core calculation}

Table~\ref{table:application_numerique} lists the dimensionless parameters obtained for nitrogen, argon, and helium nozzles, and the resulting nitrogen isentropic core contour is plotted as the dashed curve in Fig.~\ref{fig:tuyere_isentropique_azote_final}.
\begin{table*}
\caption{Dimensionless parameters governing the isentropic core calculation for nitrogen, argon, and helium nozzles with ${r_t}/{R_{ct}} = {1}/{5}$, $M_e=4$, $L=16$, and $\epsilon = 0.01$.}
\label{table:application_numerique}
\begin{ruledtabular}
\begin{tabular}{lcccccccccccc}
\textbf{Gas} & $\bm{\gamma}$ & $\bm{K}$ & $\bm{I_t}$ & $\bm{q_e}$ & $\bm{r_e}$ & $\bm{\alpha}$ & $\bm{z_e}$ & $\bm{M_\epsilon}$ & $\bm{M_\epsilon^\prime}$ & $\bm{C_0}$ & $\bm{C_1}$ & $\bm{C_2}$ \\
\hline
\textbf{N$_{\mathbf{2}}$} & $7/5$ & \num{0.40} & \num{0.13} & \num{0.87} & \num{3.27} & \num{0.25} & \num{28.67} & \num{1.00} & \num{0.48} & \num{4.31} & \num{1.93} & \num{22.01} \\
\textbf{Ar/He} & $5/3$ & \num{0.38} & \num{0.16} & \num{0.92} & \num{2.37} & \num{0.25} & \num{25.19} & \num{1.01} & \num{0.51} & \num{3.28} & \num{2.22} & \num{19.86} \\
\end{tabular}
\end{ruledtabular}
\end{table*}
The coefficients $\Gamma$, $K$, and $I_t$ depend solely on $\gamma$ and $r_t/R_{ct}$; $q_e$, $r_e$, and $\alpha$ also depend on $M_e$; $z_e$ depends on $L$; and $M_\epsilon$, $M_\epsilon^\prime$, $C_0$, $C_1$, and $C_2$ depend on $\epsilon$.
Before the boundary-layer correction is applied, the dimensionless isentropic contour is scaled to physical coordinates by multiplying by the throat radius $r_t$. Because $r_t$ sets the total gas throughput, and a wider throat generally yields a longer uniform core, $r_t$ is chosen as large as the available pumping capacity allows.

\subsection{Michel's integral method for the boundary layer}
Once the isentropic core has been computed, the next step is to determine the boundary-layer displacement thickness $\delta_1$, which quantifies the effective mass-flux deficit of the viscous fluid relative to the inviscid core (Fig.~\ref{fig:params_tuyere}). This is achieved by solving the von K\'arm\'an momentum integral equation using Michel's integral method.\cite{michel_1963} For a compressible laminar boundary layer in axisymmetric flow with a streamwise pressure gradient and wall heat transfer, the von K\'arm\'an equation reads
\begin{equation}
 \frac{C_f}{2} = \frac{d \delta_2}{d z} + \delta_2 \left( \frac{(H+2)}{u_i} \frac{d u_i}{d z} + \frac{1}{\rho_i} \frac{d \rho_i}{d z} + \frac{1}{r_i} \frac{d r_i}{d z} \right) ,
 \label{eq:Karman}
\end{equation}
where $C_f$ is the local skin-friction coefficient characterizing viscous shear at the nozzle wall, $\delta_2$ is the momentum thickness representing the momentum-flux deficit relative to the inviscid flow, and $H = \delta_1/\delta_2$ is the shape parameter [defined below in Eq.~\eqref{eq:shape_parameter}]. The quantities $u_i$, $\rho_i$, and $r_i$ denote the velocity, mass density, and radius along the isentropic core wall as functions of $z$ (subscript~$i$ denotes quantities evaluated along the isentropic wall).

Michel's integral method integrates Eq.~\eqref{eq:Karman} under the local flat-plate skin-friction assumption, yielding for a laminar boundary layer\cite{michel_1963}
\begin{align}
    \delta_1 (z) & = H (z) \delta_2 (z) \label{eq:Michel_delta1} , \\
    \delta_2 (z) & = \frac{1}{r_i} \left(\frac{\mathcal{B}_t + 0.441\,\mathcal{I}}{\varphi E} \right)^{1/2} ,
    \label{eq:Michel_delta2}
\end{align}
with
\begin{align}
 \varphi (z) & = \left( u_i^{H_c + 2} \rho_i^{1 - A} \right)^2 \label{eq:varphi} , \\
 E (z) & = \exp\left( 2B \int_{z_t}^{z} \frac{T_n - T_f}{T_i} \frac{u^\prime_i}{u_i}\, dz \right) \nonumber \\
       & = \exp\left( 2B \int_{z_t}^{z} \frac{T_n - T_f}{T_0} \frac{M^\prime_i}{M_i}\, dz \right) \label{eq:E} , \\
 \mathcal{I}(z) & = \int_{z_t}^{z} \frac{\varphi E g r_i^2 \mu_i}{\rho_i u_i}\, dz \label{eq:IN} , \\
 \mathcal{B}_t & = \varphi_t E_t \left(\frac{\delta_{1,t} r_t}{H_t}\right)^2 , \label{eq:B0}
\end{align}
where $T_n$ is the nozzle wall temperature, $T_f$ is the adiabatic wall (friction) temperature, and $T_i$ and $\mu_i$ are the temperature and dynamic viscosity along the isentropic core wall. In Eq.~\eqref{eq:varphi}, $H_c$ and $A$ are given by Eqs.~\eqref{eq:shape_parameter} and \eqref{eq:A_marquette} (for air, $A \simeq 0.667$, recovering Michel's expression $\varphi = u_i^{9.18} \rho_i^{0.667}$).\cite{michel_1963} The second equality in Eq.~\eqref{eq:E} uses $u_i^\prime / u_i = (T_i / T_0)\, M_i^\prime / M_i$ along the isentropic core [Eqs.~\eqref{eq:isentropic_relation_T} and \eqref{eq:velocity_def}], with the laminar coefficient $2B$ given by Eq.~\eqref{eq:B_marquette} ($2B = 5.80$ for air, $5.79$ for nitrogen at $Pr = 0.73$, and $5.89$ for argon and helium at $Pr = 0.66$).

In Eqs.~\eqref{eq:Michel_delta2}--\eqref{eq:B0}, $\varphi(z)$ depends on the isentropic core Mach number, $E(z)$ accounts for wall heat transfer, $\mathcal{I}(z)$ is a direct quadrature of known core quantities, $\mathcal{B}_t$ is the integration constant evaluated at the throat (subscript~$t$), and $g$ is the compressibility factor.

\subsubsection{Determination of the function \texorpdfstring{$\bm{\varphi(z)}$}{phi(z)}}
The function $\varphi(z)$ [Eq.~\eqref{eq:varphi}] is evaluated from the isentropic wall Mach number $M_i(z)$ obtained in Sec.~\ref{sec:isentropic} [Eq.~\eqref{eq:Mach_Mi}]. The local flow speed $u_i(z)$ is given by
\begin{equation}
 u_i (z) = M_i (z) \sqrt{\frac{\gamma k_B T_i (z)}{m}}, \label{eq:velocity_def}
\end{equation}
where $k_B$ is the Boltzmann constant, $m$ is the molecular (or atomic) mass of the carrier gas, and $T_i(z)$ follows from Eq.~\eqref{eq:isentropic_relation_T}.
The mass density $\rho_i(z)$ along the isentropic core wall follows from the ideal-gas isentropic relation:
\begin{equation}
 \rho_i = \rho_0 \left(\frac{T_i}{T_0}\right)^\frac{1}{\gamma-1}, \label{eq:isentropic_density}
\end{equation}
where $\rho_0$ is the carrier-gas density in the reservoir.

\subsubsection{Determination of the function \texorpdfstring{$\bm{E(z)}$}{E(z)}}
Evaluating $E(z)$ [Eq.~\eqref{eq:E}] first requires the axial derivative of the isentropic wall Mach number, $M^\prime_i$, which is computed by finite differences:
\begin{equation}
 M^\prime_i(z_j) = \frac{M_i(z_{j+1})-M_i(z_j)}{z_{j+1}-z_j} ,
\end{equation}
where index~$j$ labels consecutive grid points along the isentropic core wall, with $M^\prime_e = 0$ enforced at the nozzle exit.

The integral appearing in the exponent of $E(z)$, denoted $\mathcal{E}$, is evaluated numerically by the trapezoidal rule:
\begin{equation}
 \mathcal{E}_j = \mathcal{E}_{j-1} + (z_j - z_{j-1}) \left( \frac{\mathcal{X}_j + \mathcal{X}_{j-1}}{2} \right) ,
\end{equation}
with $\mathcal{X} = \frac{T_n - T_f}{T_0} \frac{M^\prime_i}{M_i}$.

Equation~\eqref{eq:E} then simplifies to $E = \exp(2B \mathcal{E})$.

\subsubsection{Determination of the compressibility factor \texorpdfstring{$\bm{g}$}{g}}
The compressibility factor $g$ is defined as\cite{marquette_etudes_1983}
\begin{equation}
 g = \frac{T_i}{T^*} \frac{\mu^*}{\mu_i} , \label{eq:compressibility_factor}
\end{equation}
where $\mu^*$ is the dynamic viscosity evaluated at the Monaghan reference temperature $T^*$ in the boundary layer.\cite{michel_1963} The temperature dependence of the dynamic viscosity is represented by the semi-empirical law
\begin{equation}
 \mu_i(T_i) = \zeta \mu_\mathrm{ref} \left( \frac{T_i}{T_\mathrm{ref}} \right)^\eta ,
 \label{eq:viscosite_marquette}
\end{equation}
where $\mu_\mathrm{ref}$, $T_\mathrm{ref}$, $\zeta$, and $\eta$ are gas-specific empirical parameters listed in Table~\ref{table:viscosity}.

\begin{table}
\caption{Parameters of the semi-empirical viscosity law [Eq.~\eqref{eq:viscosite_marquette}] used in the boundary-layer calculation.}
\label{table:viscosity}
\renewcommand{\arraystretch}{1.3}
\begin{ruledtabular}
\begin{tabular}{lcccc}
\textbf{Gas} & $\bm{\mu}_{\mathbf{ref}}$~\textbf{(Pa\,s)} & $\bm{T}_{\mathbf{ref}}$~\textbf{(K)} & $\bm{\zeta}$ & $\bm{\eta}$ \\
\hline
He & \num{1.887e-5} & \num{273} & \num{1} & \num{0.647} \\
Ar & \num{2.116e-5} & \num{273} & \num{1} & \num{0.93} \\
N$_2$ & \num{5.33e-6} & \num{80.6} & $\dfrac{1 + 114 / T_\mathrm{ref}}{1 + 114/T}$ & \num{0.5} \\
\end{tabular}
\end{ruledtabular}
\end{table}

The Monaghan reference temperature $T^*$ provides a semi-empirical effective temperature across the boundary layer:
\begin{equation}
 T^* = T_i + 0.54 (T_n - T_i) + 0.16 (T_f - T_i) ,
\end{equation}
where $T_f$ is the adiabatic wall (friction) temperature, i.e., the temperature an insulated, non-radiating wall would attain, given as a function of $T_i$ by
\begin{equation}
 T_f = T_i \left( 1 + P_\mathrm{th} \frac{(\gamma - 1) M_i^2}{2} \right) ,
\end{equation}
with $P_\mathrm{th}$ the wall recovery factor. For a laminar boundary layer, $P_\mathrm{th} = \sqrt{Pr}$, where $Pr$ is the Prandtl number.\cite{michel_1963} The wall temperature $T_n$ is set experimentally: it is typically held at ambient temperature, though the nozzle can be cooled (e.g., with liquid nitrogen) to thin the boundary layer and extend flow uniformity.

\subsubsection{Determination of the integral \texorpdfstring{$\bm{\mathcal{I}(z)}$}{I(z)}}
With $g$ [Eq.~\eqref{eq:compressibility_factor}], $\varphi$ [Eq.~\eqref{eq:varphi}], $E$ [Eq.~\eqref{eq:E}], $u_i$ [Eq.~\eqref{eq:velocity_def}], and $\rho_i$ [Eq.~\eqref{eq:isentropic_density}] known along the isentropic wall, the integral $\mathcal{I}(z)$ [Eq.~\eqref{eq:IN}] is evaluated via the trapezoidal rule:
\begin{equation}
 \mathcal{I}(z_j) = \mathcal{I}(z_{j-1}) + \left(z_j - z_{j-1}\right)\left(\frac{\mathcal{F}(z_j) + \mathcal{F}(z_{j-1})}{2}\right),
\end{equation}
with
\[
 \mathcal{F}(z_j) = \frac{g(z_j) \varphi(z_j) E(z_j) r_i(z_j)^2 \mu_i(z_j)}{\rho_i(z_j) u_i(z_j)}
\]
and
\[
 \mathcal{F}(z_{j-1}) = \frac{g(z_{j-1}) \varphi(z_{j-1}) E(z_{j-1}) r_i(z_{j-1})^2 \mu_i(z_{j-1})}{\rho_i(z_{j-1}) u_i(z_{j-1})}.
\]

\subsubsection{Determination of the shape parameter \texorpdfstring{$\bm{H(z)}$}{H(z)}}

The shape parameter characterizes the boundary-layer velocity profile and is parameterized from flat-plate boundary-layer solutions as\cite{michel_1963}
\begin{equation}
 H(z) = H_c + A M_i(z)^2 + B \left(\frac{T_n-T_f(z)}{T_i(z)}\right) ,
 \label{eq:shape_parameter}
\end{equation}
where $H_c = 2.591$ is the incompressible flat-plate shape parameter, and $A$ and $B$ are semi-empirical coefficients.
From numerical calculations for monatomic gases, Marquette\cite{marquette_etudes_1983} obtained the approximations
\begin{align}
 A & = 2.053 \frac{\gamma k_B}{m c_p} Pr^{0.638} , \label{eq:A_marquette} \\
 B & = -0.711 Pr + 3.412 , \label{eq:B_marquette}
\end{align}
where $m$ is the molecular (or atomic) mass of the carrier gas and $c_p$ is its specific heat capacity at constant pressure.

\subsubsection{Determination of the constant \texorpdfstring{$\bm{\mathcal{B}_t}$}{B\_t}}

The integration constant $\mathcal{B}_t$ at the nozzle throat $z_t$ is given by Eq.~\eqref{eq:B0}, which requires prescribing an initial throat displacement thickness $\delta_{1,t}$ to account for boundary-layer growth through the converging section. In practice, $\delta_{1,t}$ is typically set to \SI{e-4}{\meter}.

\subsubsection{Determination of the displacement thickness \texorpdfstring{$\bm{\delta_1}$}{delta\_1}}
Combining the preceding quantities yields the momentum thickness $\delta_2$ [Eq.~\eqref{eq:Michel_delta2}], the displacement thickness $\delta_1$ [Eq.~\eqref{eq:Michel_delta1}], and the total boundary-layer thickness $\delta$.

Adding $\delta_1$ to the isentropic core defines the physical nozzle wall $r_w$. For completeness, the total boundary-layer thickness $\delta$ is estimated from\cite{michel_1963}
\begin{equation}
 \delta = \delta_1 \left( 1 + \frac{5}{2} \frac{H_c}{H} \right) , \label{eq:delta}
\end{equation}
which yields the useful inviscid core radius $r_u$ (Fig.~\ref{fig:params_tuyere}):
\begin{equation}
    r_u = r_w - \delta .
\end{equation}
This procedure provides a practical compressible laminar boundary-layer correction for supersonic nozzles. As Michel\cite{michel_1963} cautioned, however, ``the method should give good results in uniform and accelerated flow, [but] it can only be considered as an approximation for a very fast accelerated flow.''

\subsection{Addition of the converging section}
In the final design step, a converging inlet is attached upstream of the diverging contour. Although its exact shape is less critical than that of the diverging section, it must join the throat smoothly. It is constructed as a quarter-circle arc of angle $\omega \in [0, \pi/2]$ and radius $R_\mathrm{conv}$:
\begin{align}
 R_\mathrm{conv} & = \frac{R_{ct}}{r_t}\left(r_t+\delta_{1,t}\right) , \\
 z(\omega) & = - R_\mathrm{conv} \cos(\omega) , \\
 r(\omega) & = R_\mathrm{conv}\left(1 - \sin\omega\right) + r_t + \delta_{1,t} ,
\end{align}
where $R_{ct}/r_t$ is the dimensionless throat curvature ratio chosen in Sec.~\ref{sec:step1}, and $z$ is measured here from the lowest point of the arc, i.e., from the wall throat. In version~1.2 of the accompanying program,\cite{cresu_zenodo} the diverging wall starts at Owen's throat $z_t$ along the throat streamline and is joined tangentially by this converging arc.

\subsection{Example of a nozzle profile}
All of the preceding equations have been implemented in an open-source Python program\cite{olivier_cresu,cresu_zenodo} with a graphical user interface built with IPython widgets. It runs online in a web browser (\url{https://odurif.gitlab.io/cresu/}) or locally with Voil\`a.

\begin{figure}
 \centering
 \includegraphics[width=\columnwidth]{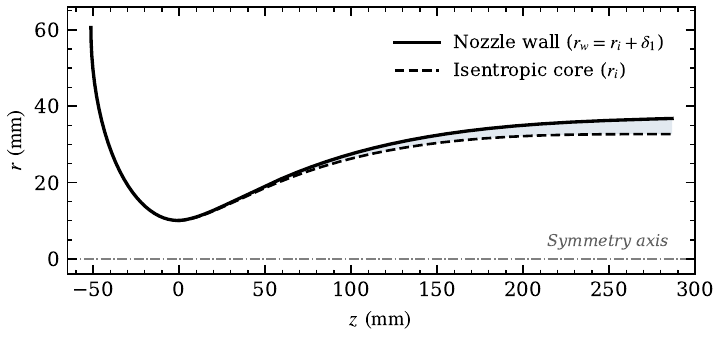}
 \caption{Upper half-profile of an axisymmetric de Laval nozzle contour for nitrogen at Mach~4 ($r_t = \SI{1}{\cm}$, $r_t/R_{ct} = 1/5$, $L = 16$, $\epsilon = 0.01$), computed with version~1.2 of the \texttt{cresu} program.\cite{cresu_zenodo} The dashed curve shows the isentropic core from Sec.~\ref{sec:isentropic}; the solid curve shows the physical wall after adding the boundary-layer displacement thickness $\delta_1$ (shaded band) for a reservoir pressure of \SI{200}{\mbar} and temperature of \SI{295}{\kelvin}.}
 \label{fig:tuyere_isentropique_azote_final}
\end{figure}

Nozzles designed with this methodology typically produce flows spanning \SI{10}{\kelvin} to \SI{150}{\kelvin} at reservoir pressures of \SI{30}{\mbar} to \SI{300}{\mbar}, achieving uniform flow lengths of up to \SI{400}{\mm} (corresponding to aerodynamic timescales of up to about \SI{500}{\micro\second}) with pumping capacities between \SI{3000}{\meter\cubed\per\hour} and \SI{30 000}{\meter\cubed\per\hour}.
Figure~\ref{fig:tuyere_isentropique_azote_final} shows a representative axisymmetric nitrogen nozzle designed to produce a Mach~4 flow from room temperature (yielding an expanded flow temperature of \SI{70}{\kelvin}).
At a reservoir pressure of \SI{200}{\mbar}, the expected flow pressure is \SI{1.3}{\mbar}, corresponding to a number density of about \SI{1.4e17}{\per\cm\cubed}. Computed with version~1.2 of the program\cite{cresu_zenodo} (incorporating the corrected Eq.~\eqref{eq:E} and tangent throat junction), the physical exit radius for $r_t = \SI{1}{\cm}$ is \SI{36.81}{\mm} (compared with \SI{36.58}{\mm} prior to those updates, a difference of about \SI{0.2}{\mm}).

\section{Theoretical flow characterization \label{sec:theoretical_characterization}}

\subsection{Reynolds number}

The dimensionless Reynolds number $Re$ measures the ratio of inertial to viscous forces and characterizes the flow regime:
\begin{equation}
 Re = \frac{\rho u D}{\mu} ,
 \label{eq:reynolds}
\end{equation}
where $u$ is the local flow velocity and $D$ is the local nozzle diameter.
It is useful to evaluate $Re$ at both the nozzle throat and the nozzle exit.
The mass density $\rho$ is given by the ideal-gas law:
\begin{equation}
 \rho = \frac{p m}{R T} ,
 \label{eq:rho_c}
\end{equation}
where $R$ is the universal gas constant, $m$ denotes the molar mass when paired with $R$ [and the molecular mass when paired with $k_B$ in Eqs.~\eqref{eq:velocity_son}, \eqref{eq:Reynolds_col}, \eqref{eq:Reynolds_sortie}, \eqref{eq:vitesse}, and \eqref{eq:vitesse_temperature}], and $T$ and $p$ are given by Eqs.~\eqref{eq:isentropic_relation_T} and \eqref{eq:pression}, respectively.

The flow velocity $u$ is
\begin{equation}
    u = M \times a ,
    \label{eq:vitesse_def}
\end{equation}
where $M$ equals the design exit Mach number at $z_e$ and is approximately \num{1} at the throat $z_t$, and the local speed of sound $a$ is
\begin{equation}
 a = \sqrt{\frac{\gamma k_B T}{m}} .
 \label{eq:velocity_son}
\end{equation}

The nozzle diameter $D$ at any cross section is related to the local volume flow rate $Q_\mathrm{flow}$ (mass flow rate divided by local density) by
\begin{equation}
 D = 2 \sqrt{\frac{Q_\mathrm{flow}}{\pi u}} ,
 \label{eq:diametre}
\end{equation}
with the throat volume flow rate given by
\begin{equation}
    Q_\mathrm{flow} = u_t\, \pi r_t^2 .
\end{equation}

Combining Eqs.~\eqref{eq:reynolds}, \eqref{eq:rho_c}, \eqref{eq:diametre}, \eqref{eq:vitesse}, and \eqref{eq:pression} yields the Reynolds number at the nozzle throat, $Re_t$, in terms of $m$, the throat dynamic viscosity $\mu$, $\gamma$, $R$, the pressure $p$ and temperature $T$ of the expanded flow, $T_0$, and the throat volume flow rate $Q_\mathrm{flow}$:
\begin{align}
 Re_t = {} & \frac{p m (\gamma + 1)}{T_0 R \mu} \times \nonumber \\
 & \left( \frac{Q_\mathrm{flow}}{\pi} \right)^{\frac{1}{2}} \left( \frac{\gamma k_B T_0}{m \left(1 + \frac{\gamma-1}{2} \right)} \right)^\frac{1}{4} \left( \frac{2 T_0}{T (\gamma + 1)} \right)^\frac{\gamma}{\gamma-1} .
 \label{eq:Reynolds_col}
\end{align}

Similarly, combining Eqs.~\eqref{eq:reynolds}, \eqref{eq:rho_c}, \eqref{eq:diametre}, and \eqref{eq:vitesse_temperature} (with local exit values of $\mu$ and $Q_\mathrm{flow}$) gives the exit Reynolds number $Re_e$:
\begin{equation}
 Re_e = \frac{2 p m}{R T \mu} \left( \frac{Q_\mathrm{flow}}{\pi} \right)^\frac{1}{2} \left( \frac{2 \gamma T k_B \left( \frac{T_0}{T} - 1\right)}{m (\gamma -1)} \right)^\frac{1}{4} .
 \label{eq:Reynolds_sortie}
\end{equation}

Four flow regimes are conventionally distinguished by Reynolds number: Stokes, laminar, transitional, and turbulent. Uniform supersonic flows generated by CRESU de Laval nozzles typically lie in the transitional regime between laminar and turbulent flow: the high-speed central core remains predominantly laminar, whereas turbulence develops in the slower-moving outer mixing layer. As $Re$ increases, turbulence encroaches inward more rapidly downstream, eventually destabilizing the laminar core.

\subsection{Knudsen number}

The dimensionless Knudsen number $K_n$ characterizes the degree of gas rarefaction:
\begin{equation}
 K_n = \frac{\lambda}{L} ,
\end{equation}
where $\lambda$ is the molecular mean free path and $L$ is the characteristic length, taken here as the flow diameter.
For a nitrogen flow at \SI{30}{\kelvin} and \SI{\sim 0.1}{\mbar}, the number density is \SI{\sim e16}{\molecules\per\cm\cubed} and the hard-sphere mean free path is \SI{\sim 70}{\micro\meter}. With a typical flow diameter of \SI{3}{\cm}, this gives $K_n \sim \num{0.002}$--\num{0.003}.

Alternatively, the von K\'arm\'an relation expresses $K_n$ in terms of $M$, $Re$, and $\gamma$:
\begin{equation}
 K_n = \frac{M}{Re} \sqrt{\frac{\gamma \pi}{2}} .
\end{equation}
For a typical nitrogen expansion with $M = 4$ and $Re = 6000$, this yields $K_n \sim \num{0.001}$.

Empirically, a gas flow is classified as continuum for $K_n < 0.001$, partially rarefied (slip-flow) for $0.001 \le K_n < 0.1$, transitional for $0.1 \le K_n < 10$, and free-molecular for $K_n \ge 10$.
The supersonic flows produced by these de Laval nozzles therefore sit right at the boundary between the continuum and partially rarefied regimes.

\subsection{Numerical characterization of supersonic flows in de Laval nozzles}
Because these flows lie near the continuum limit, they can be modeled using CFD by solving the Navier--Stokes equations with appropriate boundary-layer wall conditions. Several studies have simulated such expansions\cite{broderick_isomer-specific_2018} or iteratively optimized nozzle contours with CFD.\cite{zadvornaya_characterization_2018} At higher rarefaction, kinetic-theory approaches such as DSMC are employed.\cite{zelesnik_direct_1994, chung_low-density_1995} More recently, gas--particle jets through de Laval nozzles have also been simulated using a modified point-particle Euler--Lagrange approach.\cite{li_numerical_2021}

\section{Experimental setup and flow diagnostics \label{sec:experimental_setup}}

Experimental characterization of the uniform flow length is essential before deploying a newly manufactured nozzle for chemical kinetics measurements.

\subsection{Fabrication of nozzles}

Until recently, de Laval nozzles were fabricated almost exclusively by computer-numerical-control (CNC) turning, typically in duralumin or carbon-filled Teflon.
Today, additive manufacturing (3D printing) makes it possible to fabricate contoured de Laval nozzles within a few hours.\cite{dopp_3d_2016}

\subsection{Impact pressure measurements with a Pitot tube}
\label{sec:caracterisation_tuyeres}
\begin{figure}
 \centering
 \includegraphics{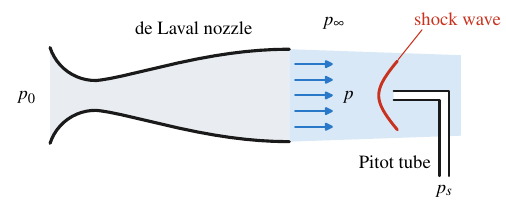}
 \caption{Detached normal shock wave upstream of a Pitot tube in supersonic flow. Here $p_0$ is the reservoir pressure, $p_\infty$ is the static pressure in the expansion chamber, $p$ is the static pressure of the supersonic flow, and $p_s$ is the impact (stagnation) pressure measured by the Pitot probe.}
 \label{fig:Pitot_onde_choc}
\end{figure}

Because of its simplicity, a Pitot tube is the standard diagnostic for verifying the axial flow profile. It measures the impact (stagnation) pressure of the supersonic flow using a stainless steel tube, a few millimeters in diameter and bent at \SI{90}{\degree}, connected to a capacitance manometer (\textit{MKS Baratron}) and positioned in the core of the jet (Fig.~\ref{fig:Pitot_onde_choc}). Inserting the probe creates a detached normal bow shock just upstream of its tip. From the measured impact pressure $p_s$ inside the tube, the local Mach number can be deduced knowing either the static pressure in the expansion chamber, $p_\infty$, or the reservoir pressure, $p_0$.
Assuming an isentropic expansion, $M$ can be determined from $p_\infty$ via the Rayleigh Pitot formula:
\begin{align}
 \frac{p_s}{p} & = \left( \frac{\gamma+1}{2} \right)^\frac{\gamma+1}{\gamma-1} M^\frac{2 \gamma}{\gamma-1} \left( \gamma M^2 - \frac{\gamma-1}{2} \right)^\frac{1}{1-\gamma} ,
 \label{eq:Rayleigh1} \\
 p & = p_\infty , \label{eq:hypothese_Rayleigh}
\end{align}
where, for a pressure-matched uniform flow with parallel streamlines, the static flow pressure $p$ equals the chamber background pressure $p_\infty$.

Alternatively, $M$ can be determined directly from the reservoir pressure $p_0$ without assuming $p = p_\infty$, using the second Rayleigh relation:
\begin{equation}
 \frac{p_s}{p_0} = \left( \frac{(\gamma+1) M^2}{(\gamma-1) M^2 + 2} \right)^\frac{\gamma}{\gamma-1} \left( \frac{\gamma+1}{2\gamma M^2 - (\gamma -1)} \right)^\frac{1}{\gamma-1} .
 \label{eq:Rayleigh2}
\end{equation}
In our apparatus, both $p_0$ and $p_\infty$ are measured directly.
Equations~\eqref{eq:Rayleigh1} and \eqref{eq:hypothese_Rayleigh} are commonly used in supersonic flight, where reservoir conditions are unavailable; aircraft typically measure $p_\infty$ with a side-mounted static port, placed far enough downstream of the probe nose for the pressure to have returned close to $p_\infty$, forming a Prandtl (Pitot-static) tube. By contrast, Eq.~\eqref{eq:Rayleigh2} is preferred in supersonic wind tunnels and CRESU chambers where $p_0$ is known. Any discrepancy between the Mach numbers obtained from Eqs.~\eqref{eq:Rayleigh1} and \eqref{eq:Rayleigh2} reflects deviations of the local flow pressure $p$ from the ambient chamber pressure $p_\infty$.

Solving Eq.~\eqref{eq:Rayleigh2} iteratively yields $M$, from which the flow temperature $T$ and static pressure $p$ follow via Eqs.~\eqref{eq:isentropic_relation_T} and \eqref{eq:pression}.

The flow velocity $u$ is equally critical for converting axial distance into kinetic reaction time.
Combining Eqs.~\eqref{eq:isentropic_relation_T}, \eqref{eq:vitesse_def}, and \eqref{eq:velocity_son} expresses $u$ as a function of Mach number:
\begin{equation}
 u(M) = \sqrt{\frac{\gamma k_B T_0 M^2}{m \left(1+\frac{\gamma-1}{2} M^2 \right)}} . \label{eq:vitesse}
\end{equation}
Equivalently, using Eq.~\eqref{eq:isentropic_relation_T}, $u$ can be written directly in terms of the flow temperature $T$:
\begin{equation}
 u(T) = \sqrt{ \frac{2 \gamma k_B T \left( \frac{T_0}{T} - 1\right)}{m (\gamma-1)} } . \label{eq:vitesse_temperature}
\end{equation}

\begin{figure}
 \centering
 \includegraphics[width=0.85\columnwidth]{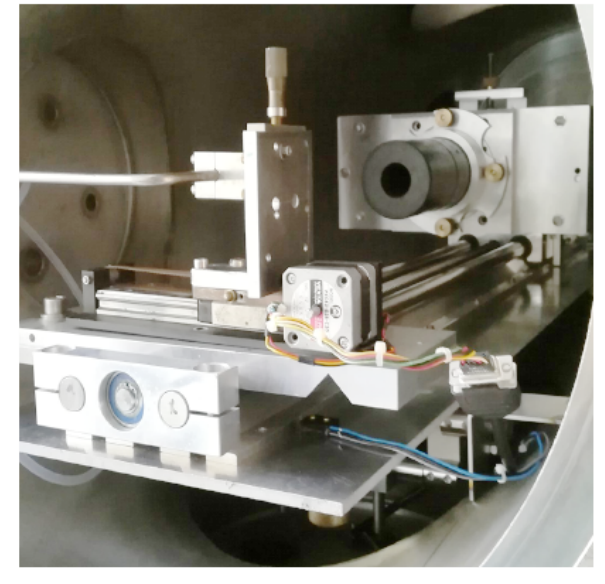}
 \caption{Photograph of the experimental setup used to qualify a de Laval nozzle by Pitot-tube impact pressure measurements.}
 \label{fig:qualification_Pitot}
\end{figure}

Figure~\ref{fig:qualification_Pitot} shows the experimental setup used for Pitot-tube nozzle qualification. The reservoir and nozzle assembly are mounted on linear rails and translated axially relative to the stationary Pitot probe to scan the flow along its centerline. Three \textit{MKS Baratron} capacitance manometers monitor the reservoir pressure $p_0$, the Pitot impact pressure $p_s$, and the expansion-chamber background pressure $p_\infty$.
In practice, the background pressure $p_\infty$ is set by throttling a butterfly valve to control the pumping conductance. Carrier gas is then admitted into the reservoir, and the flow rate $Q_\mathrm{flow}$ is adjusted so that $p_0$ closely matches the design value predicted by Eq.~\eqref{eq:pression}. Fine-tuning $p_\infty$ and $p_0$ maximizes flow uniformity and establishes the operating Mach number and flow temperature.

\section{Results and Discussion \label{sec:results}}
Consider a nitrogen de Laval nozzle operating at a flow rate of \SI{10}{\slm} (referenced to \SI{273.15}{\kelvin} and \SI{1}{atm}) to reach \SI{52}{\kelvin} ($T_0 = \SI{293}{\kelvin}$, $M = 4.81$) at a chamber pressure of \SI{0.28}{\mbar}. Evaluating Eqs.~\eqref{eq:Reynolds_col} and \eqref{eq:Reynolds_sortie} with the viscosity law of Table~\ref{table:viscosity} gives Reynolds numbers of $Re_t \approx \num{5600}$ at the throat and $Re_e \approx \num{5700}$ at the exit [since $Re = 4\dot{m}/(\pi D \mu)$ implies $Re_t/Re_e = (D_e/D_t)(\mu_e/\mu_t) \simeq 0.98$].

\subsection{Axial flow profiles from Pitot-tube impact pressure}
\begin{figure}
 \centering
 \includegraphics[width=\columnwidth]{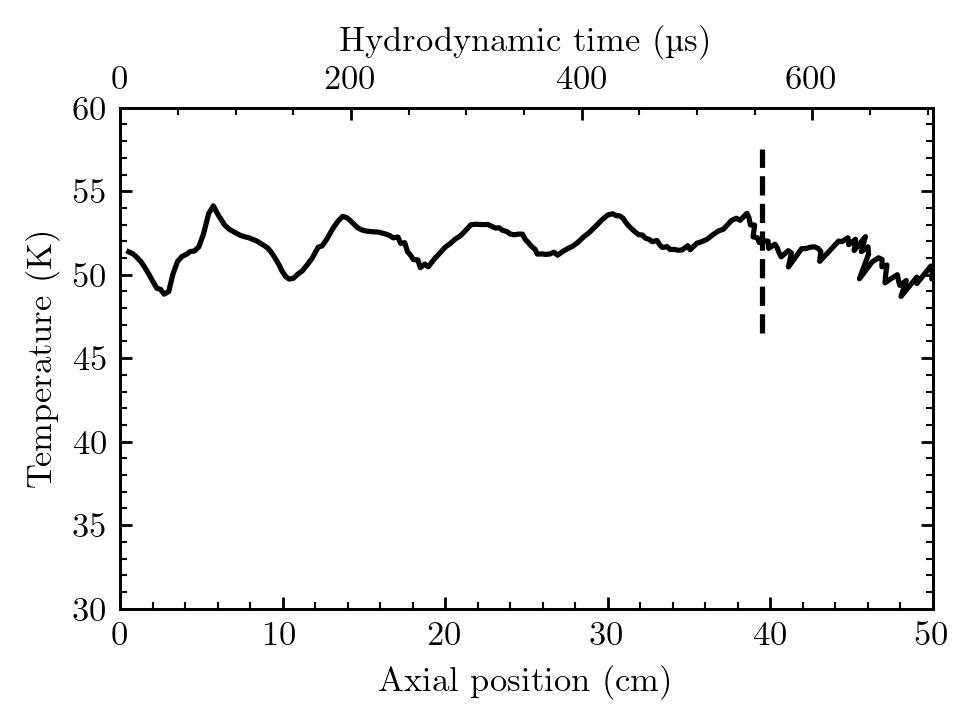}
 \caption{Axial temperature profile measured with a Pitot tube for a nitrogen de Laval nozzle. The dashed vertical line marks the end of the uniform flow region ($T=\SI{52.0}{\kelvin}$, $p=\SI{0.28}{\mbar}$, $n=\SI{3.8e16}{\per\cm\cubed}$, $M=4.8$, $T_0=\SI{293}{\kelvin}$, and $p_0=\SI{115.5}{\mbar}$).}
 \label{fig:tuyere_pitot_temperature_density}
\end{figure}

From Pitot measurements, the expansion can be mapped in terms of temperature (Fig.~\ref{fig:tuyere_pitot_temperature_density}), Mach number, number density, or impact pressure.
Uniform flow lengths reach up to \SI{40}{\cm} (Fig.~\ref{fig:tuyere_pitot_temperature_density}) at a velocity of about \SI{710}{\meter\per\second} for nitrogen at \SI{52}{\kelvin} ($T_0 = \SI{293}{\kelvin}$), corresponding to an aerodynamic (hydrodynamic) time of about \SI{500}{\micro\second} (see the top axes of Figs.~\ref{fig:tuyere_pitot_temperature_density} and \ref{fig:tuyere_pitot_impact2}). For a lighter gas such as helium, the flow velocity reaches \SI{1600}{\meter\per\second}, limiting the maximum aerodynamic time to about \SI{250}{\micro\second}. Moreover, helium boundary layers grow more rapidly than in nitrogen because helium has a higher kinematic viscosity, and its lower molecular weight typically leads to smaller mass flow rates through the throat; consequently, helium flows generally exhibit shorter uniform lengths than nitrogen flows. Conversely, helium's monatomic heat capacity ratio ($\gamma = 5/3$) enables significantly stronger cooling than diatomic nitrogen ($\gamma = 7/5$) because fewer internal degrees of freedom store thermal energy. At temperatures below \SI{\sim 40}{\kelvin}, helium is therefore the carrier gas of choice, as nitrogen and argon condense and form clusters.

\subsection{Axial flow profiles from mass spectrometry}
\label{sec:Pitot_MS}
A mass spectrometer\cite{durif_new_2021} was also used to measure the relative nitrogen density along the jet axis, providing an independent diagnostic of the flow profile.
\begin{figure}
 \centering
 \includegraphics[width=\columnwidth]{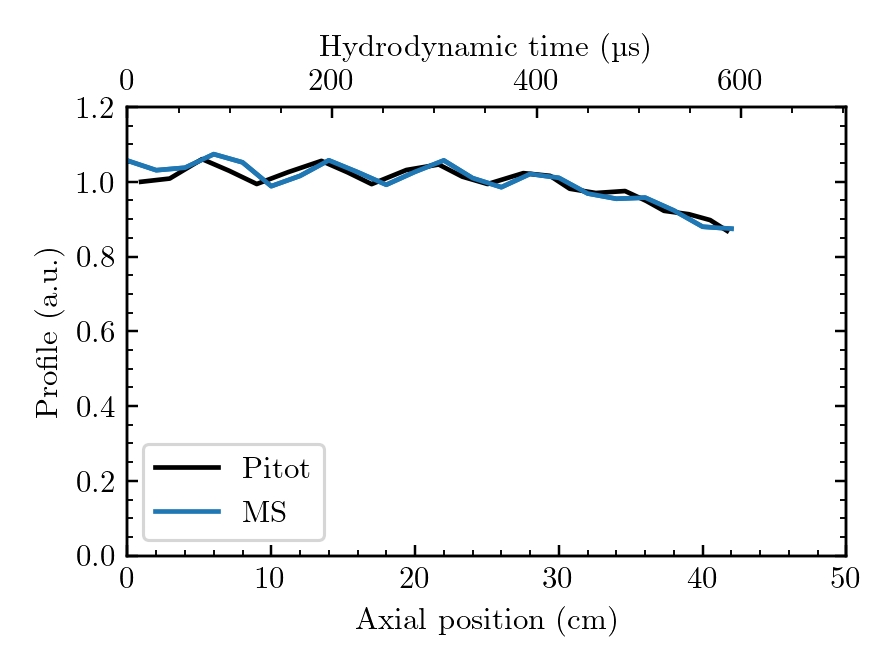}
 \caption{Comparison of axial flow profiles measured by mass spectrometry (MS, blue) and a Pitot tube (black) for the same N$_2$ nozzle.}
 \label{fig:tuyere_pitot_impact2}
\end{figure}
As shown in Fig.~\ref{fig:tuyere_pitot_impact2}, the mass-spectrometric signal faithfully reproduces the periodic shock-cell oscillations of the supersonic jet, corroborating the Pitot-tube profile.
Mapping the density profile directly by mass spectrometry is particularly valuable for chemical kinetics experiments, where axial density fluctuations must be accounted for in the data analysis. This is essential for clustering studies, in which kinetic evolution is tracked by scanning the nozzle-to-skimmer distance so that the measured signal at each position scales directly with local jet density. By contrast, this issue is far less critical for bimolecular reactions initiated by pulsed photolysis (e.g., radical reactions), where detection occurs at a fixed axial position and reaction time is scanned via the excimer-laser trigger delay,\cite{durif_new_2021} decoupling the kinetics from spatial cell oscillations. In addition, mass-spectrometric profiling directly verifies nozzle-to-skimmer alignment and monitors flow degradation when high reactant concentrations are seeded into the carrier gas, a crucial safeguard for the reliability of CRESU kinetic measurements.

\subsection{Effect of added reactants on flow uniformity}
Adding reactants to the carrier gas can strongly perturb flow uniformity.
Uniformity profiles as a function of reactant concentration were recorded using both Pitot impact pressure measurements and mass spectrometry. While mass spectrometry revealed a pronounced degradation of uniformity (typically a sharp drop in the uniform flow length once the reactant mole fraction exceeded \SI{\sim 1}{\percent}), the Pitot-tube traces showed little apparent loss of uniformity. Instead, higher reactant densities caused the measured Pitot impact pressure to decrease. Although consistent with enhanced turbulence and total-pressure losses, inserting a lower $p_s$ into Eq.~\eqref{eq:Rayleigh2} produces an artificially higher inferred Mach number and thus an apparently colder flow, contradicting the expected warming trend. Correcting $\gamma$ for the gas mixture acts in the opposite direction: polyatomic reactants, which possess far more internal degrees of freedom than the diatomic carrier gas, lower $\gamma$ and thus raise the inferred temperature. This correction, however, relies on the same relations.
The discrepancy arises because Rayleigh's relations [Eqs.~\eqref{eq:Rayleigh1}--\eqref{eq:Rayleigh2}] assume an isentropic, uniform expansion, conditions that break down at elevated reactant loadings; the inferred flow pressure $p$ then diverges from the chamber static pressure $p_\infty$, rendering the Pitot-derived temperature unphysical. Direct thermometric measurements, such as PLP-LIF rotational spectroscopy, would be required to quantify the actual warming of the jet in the presence of reactants. Overall, the influence of added reactants on flow uniformity and temperature remains poorly understood and warrants further study. (Note added in this revised arXiv version: subsequent concerns regarding density drops, mixing and diffusion effects, and flow non-uniformity in reactant-seeded uniform supersonic reactors are discussed further in Ref.~\onlinecite{durif_commentary_2023}; a dedicated quantitative investigation of these limitations lies beyond the scope of the present nozzle-design article.)

\section{Outlook \label{sec:outlook}}
\begin{figure}
 \centering
 \includegraphics[width=\columnwidth]{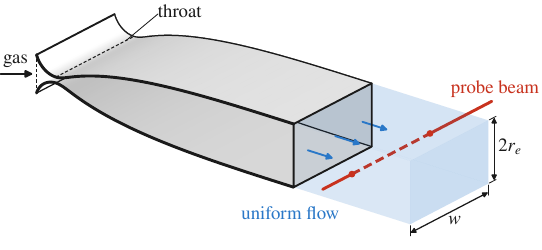}
 \caption{Conceptual design of a planar de Laval nozzle with rectangular cross sections (the near side wall is omitted for clarity). The contour, designed for planar flow (nitrogen at Mach~4, isentropic core only), is translated along the width $w$; $r_e$ is the exit half-height. A probe beam crosses the uniform flow over the full width $w$.}
 \label{fig:CRESU_plan}
\end{figure}

Next-generation spectroscopic diagnostics coupled to uniform supersonic flows, such as CRDS\cite{suas-david_uniform_2019} and CP-FTMW,\cite{oldham_chirped-pulse_2014, abeysekera_chirped-pulse_2014} typically probe the jet transversely. Because the probe beam traverses both the cold isentropic core and the warmer boundary layer and chamber background gas, separating the core signature from background contributions is challenging. Although boundary-layer contributions can sometimes be subtracted by translating the probe beam off axis or recording static-gas reference spectra without flow, the steep temperature and density gradients across the shear layer often complicate spectral analysis. In photolysis-initiated reaction studies, this difficulty can be mitigated by passing the excimer laser through an aperture matched to the isentropic core so that radicals and their reaction products are generated exclusively within the cold core. That strategy, however, is inapplicable to molecular clustering studies, where clusters form spontaneously throughout the expansion. One remedy is to extract only the isentropic core through a narrow skimmer slit into a secondary high-vacuum detection chamber, as in the CRESUSOL apparatus.\cite{durif_new_2021} An alternative route to higher spectroscopic sensitivity is to increase the optical path length across the isentropic core by using planar de Laval nozzles (Fig.~\ref{fig:CRESU_plan}).
A planar de Laval nozzle would generate a dense, uniform sheet flow well suited to transverse spectroscopic probing. Whereas a conventional axisymmetric nozzle is generated by revolving a 2D contour $(z, r)$ around the symmetry axis, a planar nozzle is formed by translating a 2D contour along a straight transverse width $w$ (Fig.~\ref{fig:CRESU_plan}). The two geometries, however, require different contours. Translational invariance ensures that the flow does not depend on the transverse coordinate, but the flow cross section then scales as $r$ instead of $r^2$. For nitrogen, Mach~4 requires an exit-to-throat area ratio of 10.7, i.e., a height ratio of 10.7 for a planar nozzle but a radius ratio of only 3.27 for an axisymmetric one. Translating the axisymmetric contour of Fig.~\ref{fig:tuyere_isentropique_azote_final} would thus lower the exit Mach number to about 2.7 ($T \approx \SI{118}{\kelvin}$ instead of \SI{70}{\kelvin}). A planar nozzle must therefore be designed with the planar form of the equations: Owen's throat solution is replaced by its planar counterpart, the factor $r$ is removed from the mass flux integrals, the terms in $F$ and $G$ are dropped from Eqs.~\eqref{eq:differentiel1} and \eqref{eq:differentiel2}, and the term in $dr_i/dz$ is dropped from Eq.~\eqref{eq:Karman}.

In such a nozzle, boundary-layer encroachment is governed by the narrow dimension orthogonal to the flow plane. Provided the exit half-height of the planar nozzle matches the exit radius $r_e$ of a reference axisymmetric nozzle, the boundary layer should reach a comparable thickness, yielding a similar uniform flow length. For a wide nozzle, the primary penalty is an increased gas throughput. For the same gas, reservoir conditions, and Mach number, the flow rate is proportional to the exit cross section of the isentropic core, which is $2 r_e w$ for a rectangular nozzle instead of $\pi r_e^2$. The volume flow rate $Q$ is therefore
\begin{equation}
 Q_\mathrm{plan} = Q_\mathrm{axi} \, \frac{2 w}{\pi r_e} ,
\end{equation}
where $w$ is the width of the isentropic core (Fig.~\ref{fig:CRESU_plan}).

Thus, for planar nozzles, the transverse width $w$ and the uniform length must be traded off against the available pumping capacity. Moreover, the two-dimensional design does not include the boundary layers that develop on the side walls and in the corners. The side walls must be displaced outward accordingly, and $w$ must remain large compared with the thickness of their boundary layers. The design of planar nozzles of finite width, including the shape of their lateral ends, calls for three-dimensional simulations and is left for future work. Experimental testing is still required to validate this concept.

\section{Conclusion \label{sec:conclusion}}
We have presented a complete methodology for designing contoured de Laval nozzles that produce uniform supersonic flows for very low-temperature chemical kinetics.
Experimental characterizations in pure carrier gas, without added reactants, confirm that nozzles designed with this method generate uniform flows persisting for hundreds of microseconds at temperatures down to a few kelvin, providing a versatile wall-less reactor for spectroscopic and mass-spectrometric studies of gas-phase reactive collisions. For quantitative kinetic measurements, particular care must be taken regarding the perturbation of flow uniformity and temperature by added reactants.\cite{durif_commentary_2023}
Used for three decades in experimental molecular physics and laboratory astrophysics, this nozzle-design method is made openly available to the broader CRESU community.\cite{olivier_cresu,cresu_zenodo}

\begin{acknowledgments}
The author thanks Andr\'e Canosa for helpful discussions and Jonathan Thi\'evin for developing the Pitot acquisition setup. The author also thanks two anonymous reviewers for constructive comments that substantially improved the manuscript.
\end{acknowledgments}

\section*{Author Declarations}
\subsection*{Conflict of interest}
The author has no conflicts to disclose.

\section*{Data and Code Availability}
Version~1.2 of the accompanying \texttt{cresu} program,\cite{cresu_zenodo} used to compute the nozzle profiles of Figs.~\ref{fig:tuyere_isentropique_azote_final} and~\ref{fig:CRESU_plan}, is openly available on Zenodo at \url{https://doi.org/10.5281/zenodo.25562602}. The experimental data that support the findings of this study are available from the corresponding author upon reasonable request.

\bibliography{references}

\end{document}